\documentclass{article}

\usepackage{amssymb}
\usepackage{amsmath}
\usepackage[pdftex]{graphicx}

\begin{document}
\title{Effects of Nonmagnetic Holes on Skyrmionic Bubbles in a Heisenberg Model with Dipole-dipole Interactions}

\author{Terufumi Yokota\\
{\it College of Engineering, Nihon University}\\
{\it Koriyama, Fukushima, 963-8642, Japan}}

\maketitle

\begin{abstract}
Magnetic skyrmions are observed in ferromagnets with dipole-dipole interactions. Effects of nonmagnetic holes smaller than the skyrmions on the stability of the magnetic skyrmions are investigated by solving the stochastic Landau-Lifshitz-Gilbert equation for the Heisenberg model with dipole-dipole interactions. As nonmagnetic holes increase, the size of  circular skyrmionic bubbles seems to become smaller. In addition, deformed as well as elongated skyrmionic bubbles appear. For volume ratio of nonmagnetic holes equal or more than $20\%$, shapes of bubbles become irregular.  
\end{abstract}

\newpage
\section{Introduction}
Possible existence of magnetic skyrmions in two dimensional Heisenberg model in the continuous space approximation, which is the three component nonlinear sigma model, was suggested long ago\cite{bp}. Magnetic skyrmions are stabilized by the Dzyaloshinskii-Moriya (DM) interaction that appears in spin systems with non-centrosymmetric lattice\cite{rbp, metal}.

Magnetic skyrmions have been observed also in centrosymmetric magnets with long-range dipole-dipole interactions\cite{knihm, knhim}. Dipole-dipole interactions turn a ferromagnet into a spin system with frustration, which can induce magnetic skyrmions\cite{e}. In Refs.\cite{knihm, knhim}, circular magnetic skyrmions, non-topological magnetic bubbles, and elongated skyrmionic bubbles with submicron to micron size are observed. In addition to the exchange and dipole-dipole interactions, uniaxial anisotropy stabilizes the magnetic skyrmions\cite{knhim,y}. Magnetic skyrmions appear in a limited region of the parameter space with respect to $\omega /J$ and $\lambda /J$ where $J$, $\omega$, and $\lambda$ are the strengths of the nearest-neighbor ferromagnetic exchange interaction, the dipole-dipole interaction, and the uniaxial anisotropy, respectively, for the model\cite{y}. In zero magnetic field, $\omega /J$ determines the length scale of spin textures\cite{y2,y3}. The diameter and the domain wall width of magnetic skyrmions depend on the strength of the magnetic field\cite{y4}. The helicity of the skyrmions, which represents how the spins of a skyrmion swirl is not definite and both clockwise and counterclockwise swirling spin directions are observed\cite{knihm, knhim}. In the non-centrosymmetric magnets, the helicity is definite.

Magnetic skyrmions are formed in various magnetic materials that cannot be perfect crystal and contain some defects. Effects of nonmagnetic impurities have been investigated in the two-dimensional Heisenberg model with DM interaction by the Monte Carlo simulations\cite{setal}. Elongated skyrmions (bimerons) appear even for a small percentage of magnetic impurities. Elongated skyrmions can be interpreted as bimerons\cite{e2}.

In this paper, effects of nonmagnetic holes smaller than the magnetic bubbles are investigated in the Heisenberg model with dipole-dipole interactions on a layered square lattice. Continuous space approximation that would be appropriate to investigate skyrmionic bubbles of submicron to micron size\cite{knihm, knhim} is applied and the stochastic Landau-Lifshitz-Gilbert (LLG) equation is solved numerically. Both clockwise and anticlockwise swirling magnetic skyrmions appear for the nonrandom system. As the ratio of nonmagnetic holes increases, some of the magnetic bubbles deform and elongated skyrmions (bimerons) are created. For even higher ratio of nonmagnetic holes, shapes of the magnetic bubbles become irregular.

In Sec. 2, the Heisenberg model with dipole-dipole interactions and nonmagnetic holes is introduced and the method to solve the stochastic LLG equation for the model numerically is explained. Results are given in Sec. 3. Summary and discussion are given in Sec. 4.

\section{Model and Equation}
The Hamiltonian of the anisotropic Heisenberg model with dipole-dipole interactions and nonmagnetic holes is given by the sum of the following four terms
\begin{equation}
\mathcal{H}=\mathcal{H}_{ex}+\mathcal{H}_{dip}+\mathcal{H}_{ani}+\mathcal{H}_{h}.
\end{equation}
The exchange interaction term is given by
\begin{equation}
\mathcal{H}_{ex}=-J\sum_{<i, j>n.n}(\epsilon_i {\bf S}_i)\cdot (\epsilon_j {\bf S}_j )
\end{equation}
where $J>0$ is the coupling constant that determines the energy scale. The summation is taken only for nearest-neighbor pairs of the layered square lattice sites. Although the Hamiltonian is represented as the sum on the layered square lattice, the spin on a site represents an average of magnetization over the volume much larger than a single atomic volume and continuous space approximation would be appropriate, which will be used shortly. Similar rescaling but without using continuous space approximation has been applied to investigate the stability of biskyrmions for the Hamiltonian without randomness\cite{cgc}. The quenched random variable $\epsilon_i$ takes $0$ on the nonmagnetic holes and $1$ on the magnetic regions. The proportion of the magnetic regions is represented by $\rho$. For nonrandom case, $\rho = 1.0$. The classical spin ${\bf S}_i$ is a three-dimensional vector with unit length located at a lattice site $i$ of the layered square lattice with periodic boundary for the $L\times L$ two-dimensional sheets and the free boundary condition for the direction perpendicular to the sheets. The number of the sheets is $2L_z +1$. The system size is $L = 64$ and $L_z = 2$ in this paper. Thin magnetic materials where magnetic skyrmions are formed are represented by the layered square lattice used in the simulations. The long-range dipole-dipole interaction term is
\begin{equation}
\mathcal{H}_{dip}=-\omega\sum_{<i, j>}\frac{3(\epsilon_i {\bf S}_i \cdot{\bf R}_{ij})(\epsilon_j {\bf S}_j \cdot{\bf R}_{ij})-\epsilon_i {\bf S}_i \cdot{\epsilon_j \bf S}_j R_{ij}^2}{R_{ij}^5}
\end{equation}
where ${\bf R}_{ij}$ is the vector from a site $i$ to a site $j$ and $R_{ij} = |{\bf R}_{ij}|$. The uniaxial anisotropy term is given by
\begin{equation}
\mathcal{H}_{ani}=-\lambda\sum_i \epsilon_i (S_i^z )^2
\end{equation}
where $z$ is the direction perpendicular to the square lattice layers.  The magnetic field term is
\begin{equation}
\mathcal{H}_h =-h\sum_i \epsilon_i S_i^z .
\end{equation}
where $h$ is the external magnetic field.

The stochastic LLG equation that is effective on the magnetic sites is given by
\begin{equation}
\frac{d{\bf S}_i(t)}{dt}=-{\bf S}_i(t)\times\left({\bf B}_i(t)+\gamma{\bf S}_i(t)\times{\bf B}_i(t)\right)
\end{equation}
where ${\bf B}_i (t)=-\frac{\delta\mathcal{H}}{\delta{\bf S}_i(t)}+{\boldsymbol \xi}_i(t)$ and $\gamma$ is the damping constant. ${\boldsymbol \xi }_i (t)$ represents Gaussian thermal noise, which satisfies
\begin{eqnarray}
&&<{\boldsymbol \xi }_i (t)>={\bf 0}\nonumber\\
&&<\xi^a_i (t)\xi^b_j (t')>=\delta_{ab}\delta_{ij}\delta (t-t')\frac{2\gamma}{1+\gamma^2}T
\end{eqnarray}
where $<\cdots >$ is the thermal average, $T$ is the temperature, and the index $a$ represents the vector component \cite{gl}. $\delta_{ab}$ and $\delta_{ij}$ are the Kronecker deltas and $\delta (t-t')$ is the Dirac delta function. The absolute value of the spin variables remain unity while the stochastic LLG equation is solved numerically.

The exchange interaction part of ${\bf B}_i$ is defined as
\begin{equation}
{\bf B}_{ex} \equiv -\frac{\delta\mathcal{H}_{ex}}{\delta{\bf S}({\bf r}, n_z )} = J\epsilon_i \sum_{j (n. n. of i)}\epsilon_j{\bf S}_j \equiv J\epsilon_i \sum_{j (n. n. of i)}{\tilde{\bf S}}_j
\end{equation}
where the site $i$ is represented by $({\bf r}, n_z )$ using the position of the two-dimensional sheet ${\bf r}$ and the index number of the sheet $n_z$. ${\tilde{\bf S}}_j$ is defined by ${\tilde{\bf S}}_j \equiv \epsilon_j {\bf S}_j$. The dipolar part is defined as
\begin{equation}
{\bf B}_{dip} \equiv -\frac{\delta\mathcal{H}_{dip}}{\delta{\bf S}({\bf r}, n_z )} = \omega\sum_{j (\ne i)}\frac{3\epsilon_i {\bf R}_{ij}(\tilde{\bf S}_j \cdot{\bf R}_{ij}) -\epsilon_i \tilde{\bf S}_j R_{ij}^2}{R_{ij}^5}.
\end{equation}
The anisotropic term is given by
\begin{equation}
{\bf B}_{ani} \equiv -\frac{\delta\mathcal{H}_{ani}}{\delta{\bf S}_i} = 2\lambda\epsilon_i S_i^z {\bf e}_k
\end{equation}
where ${\bf e}_k$ is the unit vector for the $z$ direction. The magnetic field term is given by
\begin{equation}
{\bf B}_{h} \equiv -\frac{\delta\mathcal{H}_{h}}{\delta{\bf S}_i} = h\epsilon_i {\bf e}_k.
\end{equation}

The continuous space approximation is applied to describe the skyrmionic bubbles in the system with dipolar interactions\cite{knihm, knhim}. For the exchange interaction part, the nearest neighbor sum is replaced by the derivative. The sum for the dipolar interaction part is replaced by the integral\cite{y3}. In the numerical simulations, Fourier transformed stochastic LLG equation is used. The exchange interaction part is given by
\begin{eqnarray}
{\bf B}_{ex}({\bf k}, n_z) &=& -J\frac{1}{L^2}\sum_{{\bf k}'}\epsilon ({\bf k} - {\bf k}', n_z)[\tilde{\bf S}({\bf k}', n_z)(k'^2 +2)\nonumber\\
&& - \tilde{\bf S}({\bf k}', n_z +1) - \tilde{\bf S}({\bf k}', n_z -1)]\nonumber\\
\end{eqnarray}
where $ \epsilon ({\bf k}, n_z)$ and $\tilde{\bf S}({\bf k}, n_z)$ are the two-dimensional Fourier transforms for $\epsilon_i = \epsilon ({\bf r}, n_z)$ and $\tilde{\bf S}({\bf r}, n_z)$, respectively, and $k' = \vert {\bf k}'\vert$. The $x$ component of the dipolar part is given by
\begin{eqnarray}
B^x_{dip}({\bf k}, n_z)&=&\omega\frac{1}{L^2}\sum_{n_z'}\sum_{{\bf k}'}[\tilde{S}_x({\bf k}', n_z')G_x({\bf k}', n_z -n_z')+3\tilde{S}_y({\bf k}', n_z')G_{xy}({\bf k}', n_z -n_z')\nonumber\\
&&\hspace{2cm}
+3\tilde{S}_z({\bf k}', n_z')G_{xz}({\bf k}', n_z -n_z')]\epsilon ({\bf k} - {\bf k}', n_z)
\end{eqnarray} 
where
\begin{eqnarray}
G_x ({\bf k}', n_z - n'_z)=\left\{ \begin{array}{ll}
                       -2\pi k'\left(\frac{k'_x}{k'}\right)^2 e^{-k\vert n_z - n'_z \vert}&
                           \qquad (n_z \ne n'_z)\\
                          \noalign{\vskip 0.2cm}
                       -2\pi k'\left(\frac{k'_x}{k'}\right)^2 +\frac{\pi}{d}&
                           \qquad (n_z = n'_z),\\
                   \end{array}\right.       
\end{eqnarray}
\begin{equation}
G_{xy} ({\bf k}', n_z - n'_z)=-\frac{2\pi}{3}\frac{k'_x k'_y}{k'}e^{-k\vert n_z - n'_z \vert},
\end{equation} 
and
\begin{eqnarray}
G_{xz} ({\bf k}', n_z - n'_z)=\left\{ \begin{array}{ll}
                       \frac{i\pi}{3}k'_x e^{-k'\vert n_z - n'_z\vert}&
                           \qquad (n_z\ne  n'_z)\\
                          \noalign{\vskip 0.2cm}
                       0&
                           \qquad (n_z = n'_z),\\
                   \end{array}\right.       
\end{eqnarray}
where $d$ is the cutoff length, which is the lower-limit for the dipole-dipole interactions and $d = \pi / 2$ is used in this paper. Similar expressions hold for the $y$ and $z$ components of the dipolar part.

\section{Results}
Magnetic domain patterns are obtained from the numerical solutions of the stochastic LLG equation. To improve numerical stability, implicit Gauss-Seidel method with fractional step is used\cite{wge}. The parameters are $J = 2.0$, $\omega = 0.18$, $\lambda = 0.58$, and $h = 0.3$. The damping constant $\gamma$ is set to $1.0$. The initial directions of the spins are random. Time evolution of the system is continued to $t = 1000$ with the time step of $\Delta t = 0.05$ at the temperature $T = 0.36$. Because of the limitation in available computer resources, only one random realization of the hole positions for each $\rho$ is studied. Moreover, only one case of initial random spin orientations for each $\rho$ is calculated. The same random spin directions except for the hole positions are set for all $\rho$'s. The final computational time is rather short so that the obtained spin configurations can be metastable. These shortcomings should be overcome in the future. 

Spin texture of the central $x-y$ layer for the nonrandom ($\rho = 1.0$) case is depicted in Fig. 1.
\begin{figure}
 \begin{minipage}{0.20\hsize}
    \includegraphics[width=25mm]{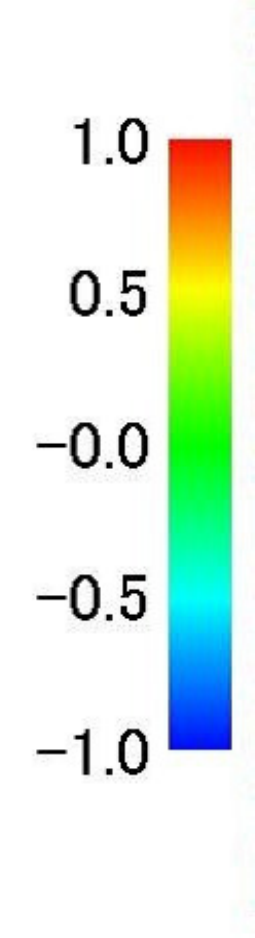}
 \end{minipage}
 \begin{minipage}{0.80\hsize}
   \includegraphics[width=100mm]{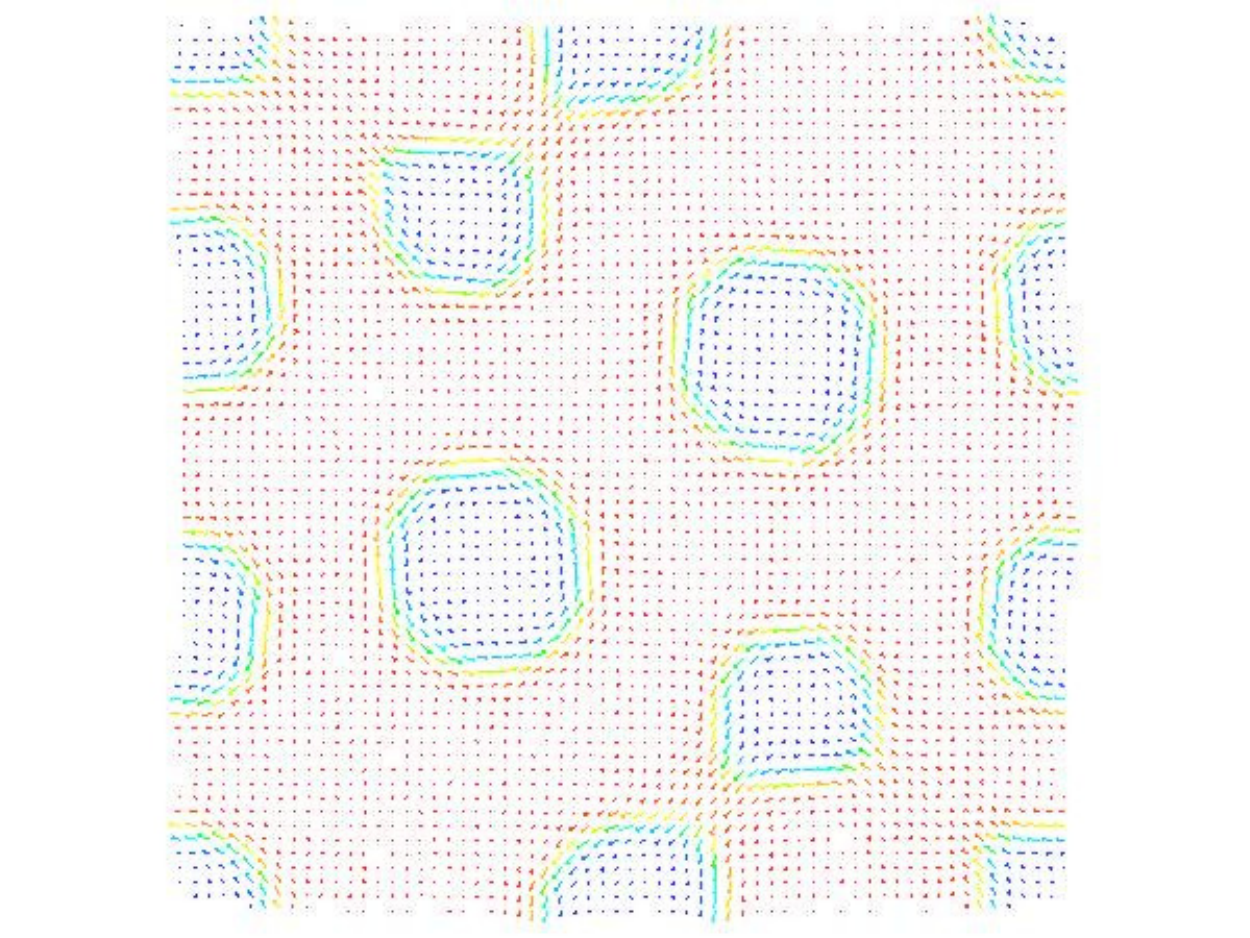}
 \end{minipage}
\caption{Spin texture of the central layer for $\rho = 1.0$. The color legend shows the value of $S^z$.}
\end{figure}
The arrows show the spin directions $(S_i^x, S_i^y)$ of each lattice site. The colors represent the values of $S_i^z$. The color legend is shown in the figure. The arrowed lines are long for the sites with $S_i^z \simeq 0$. They look points for $S_i^z \simeq\pm 1$ in the figure. There are two right-handed and two left-handed swirling circular magnetic skyrmions. In addition, there are four magnetic bubbles without spin rotation.

Spin texture of the central layer for $1\%$ magnetic holes ($\rho = 0.99$) is depicted in Fig. 2.
\begin{figure}
  \includegraphics[width=100mm]{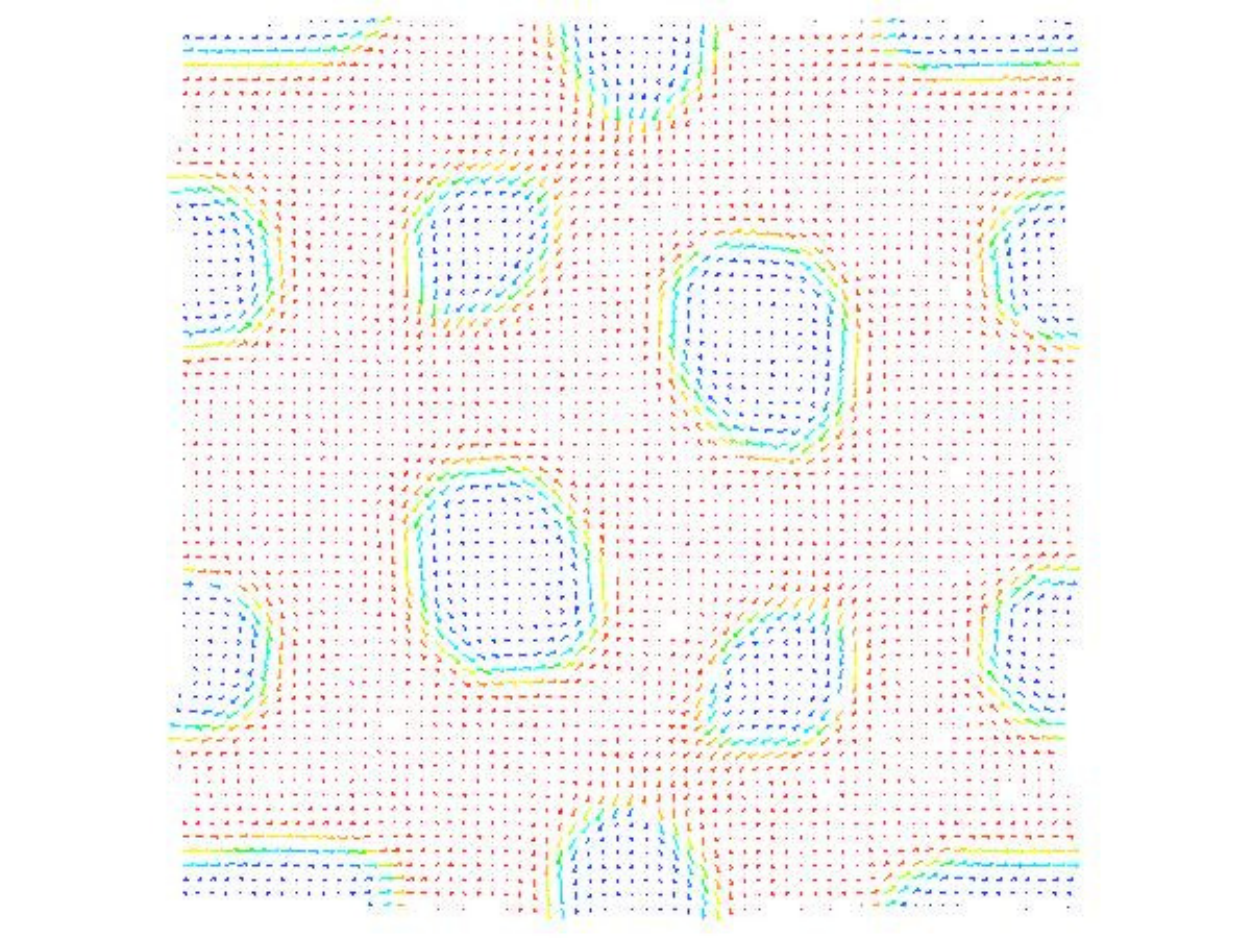}
\caption{Spin texture of the central layer for $\rho = 0.99$. The colors represent the values of $S^z$ in the same way as Fig. 1.}
\end{figure}
For this figure and the following Figs. 3 - 5, the colors represent the values of $S^z$ in the same way as Fig. 1. Two larger magnetic skyrmions among the four skyrmions become a little distorted circles. In addition, one magnetic bubble without spin rotation becomes elongated.

Spin texture of the central layer for $5\%$ magnetic holes ($\rho = 0.95$) is depicted in Fig. 3.
\begin{figure}
  \includegraphics[width=110mm]{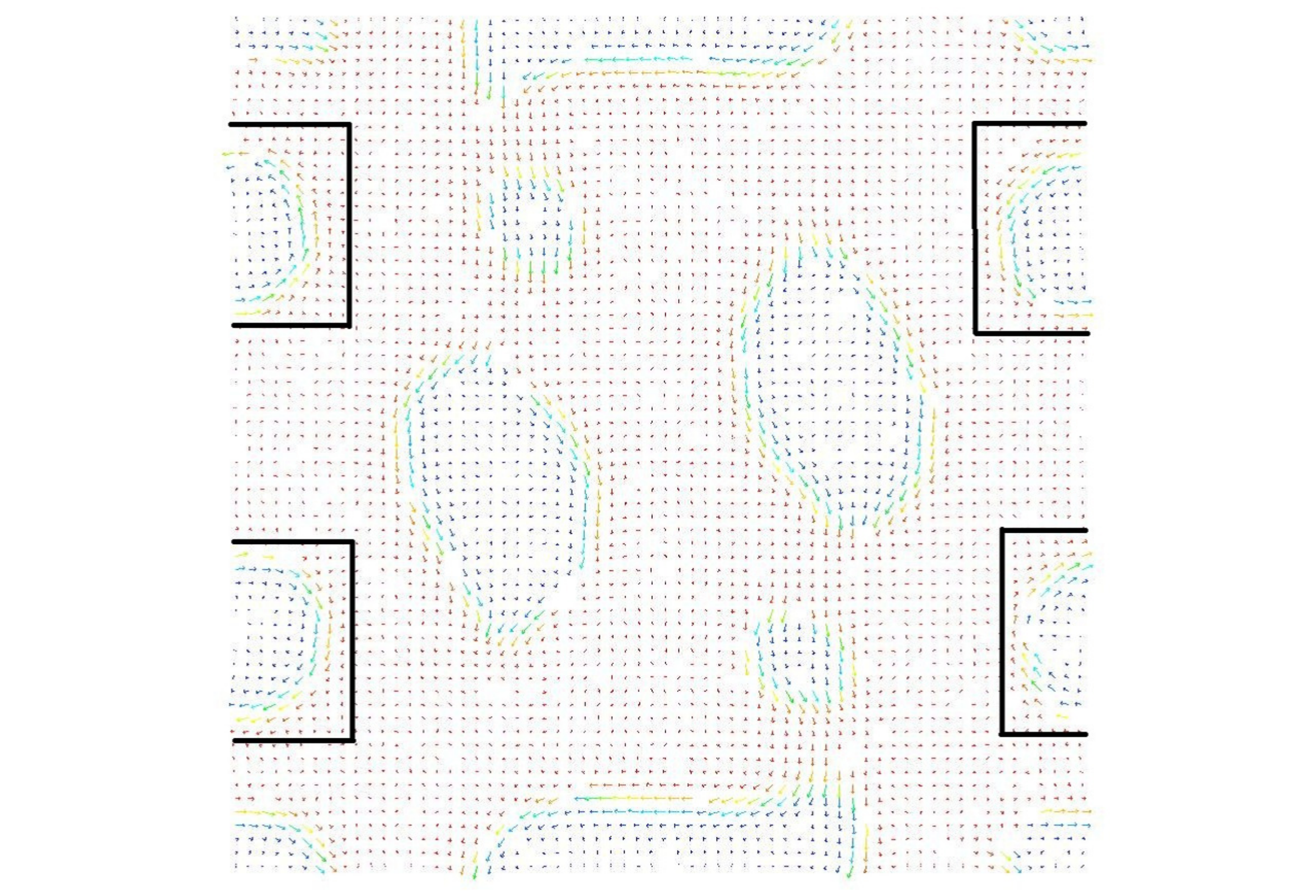}
\caption{Spin texture of the central layer for $\rho = 0.95$. The colors represent the values of $S^z$ in the same way as Fig. 1. The skyrmions are surrounded by the black lines}
\end{figure}
The two large deformed magnetic skyrmions for $\rho = 0.99$ change into non topological spin textures, which can be seen by comparing with Fig. 2. In addition, there are two magnetic skyrmions surrounded by the black lines in the figure and four non topological spin textures of which two are elongated.

Spin texture of the central layer for $10\%$ magnetic holes ($\rho = 0.9$) is depicted in Fig. 4.
\begin{figure}
  \includegraphics[width=115mm]{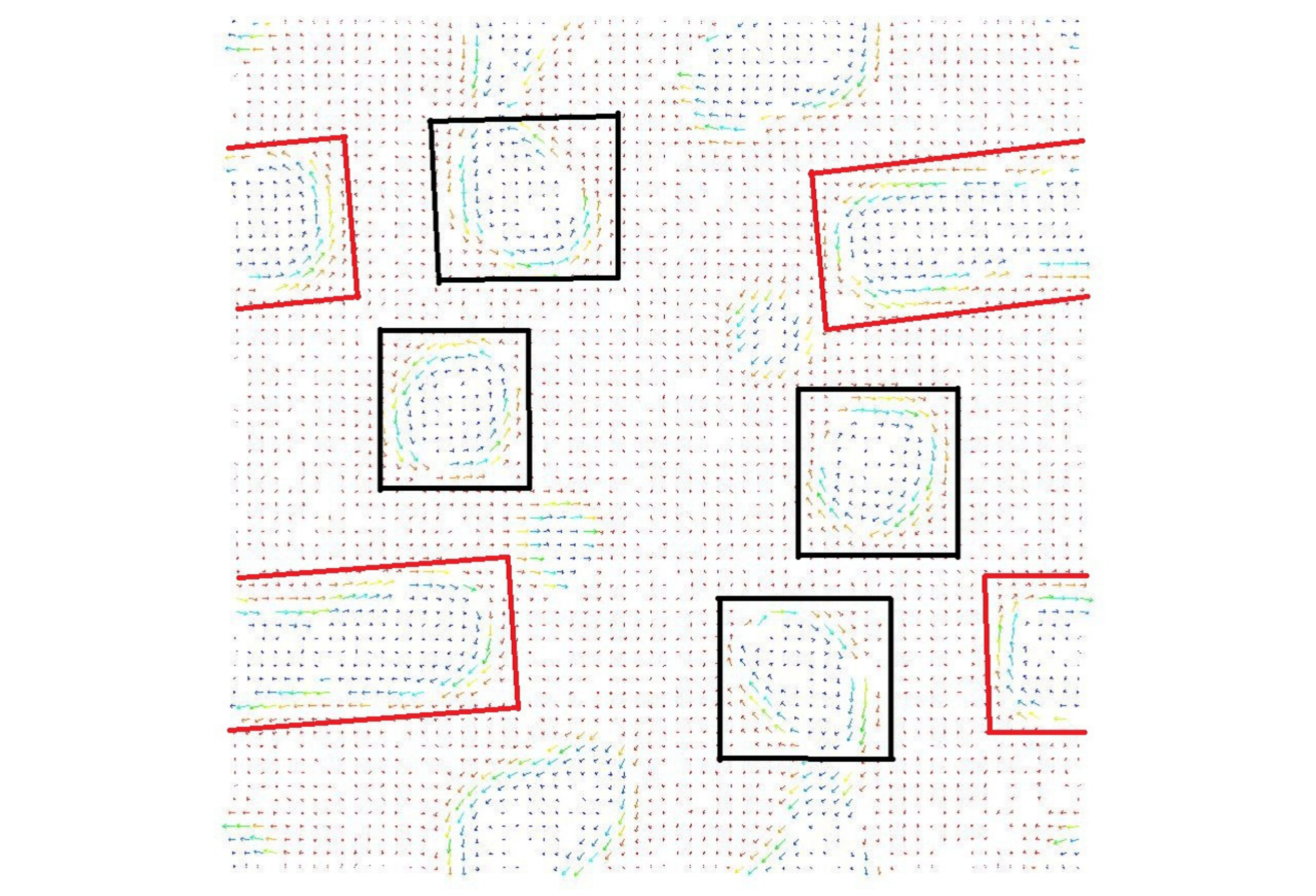}
\caption{Spin texture of the central layer for $\rho = 0.9$. The colors represent the values of $S^z$ in the same way as Fig. 1. The skyrmions are surrounded by the black lines. Two elongated skyrmions are surrounded by the red lines.}
\end{figure}
The locations of the magnetic bubbles become rather different from the previous figures for $\rho = 1.0$, $0.99$, and $0.95$. This can be an effect of the magnetic holes. There seem to be six magnetic skyrmions surrounded by the red and black lines, of which two surrounded by the red lines are elongated magnetic skyrmions (bimerons). Two other magnetic skyrmions are circular and the remaining two are a little deformed magnetic skyrmions.

Spin texture of the central layer for $20\%$ magnetic holes ($\rho = 0.8$) is depicted in Fig. 5.
\begin{figure}
  \includegraphics[width=115mm]{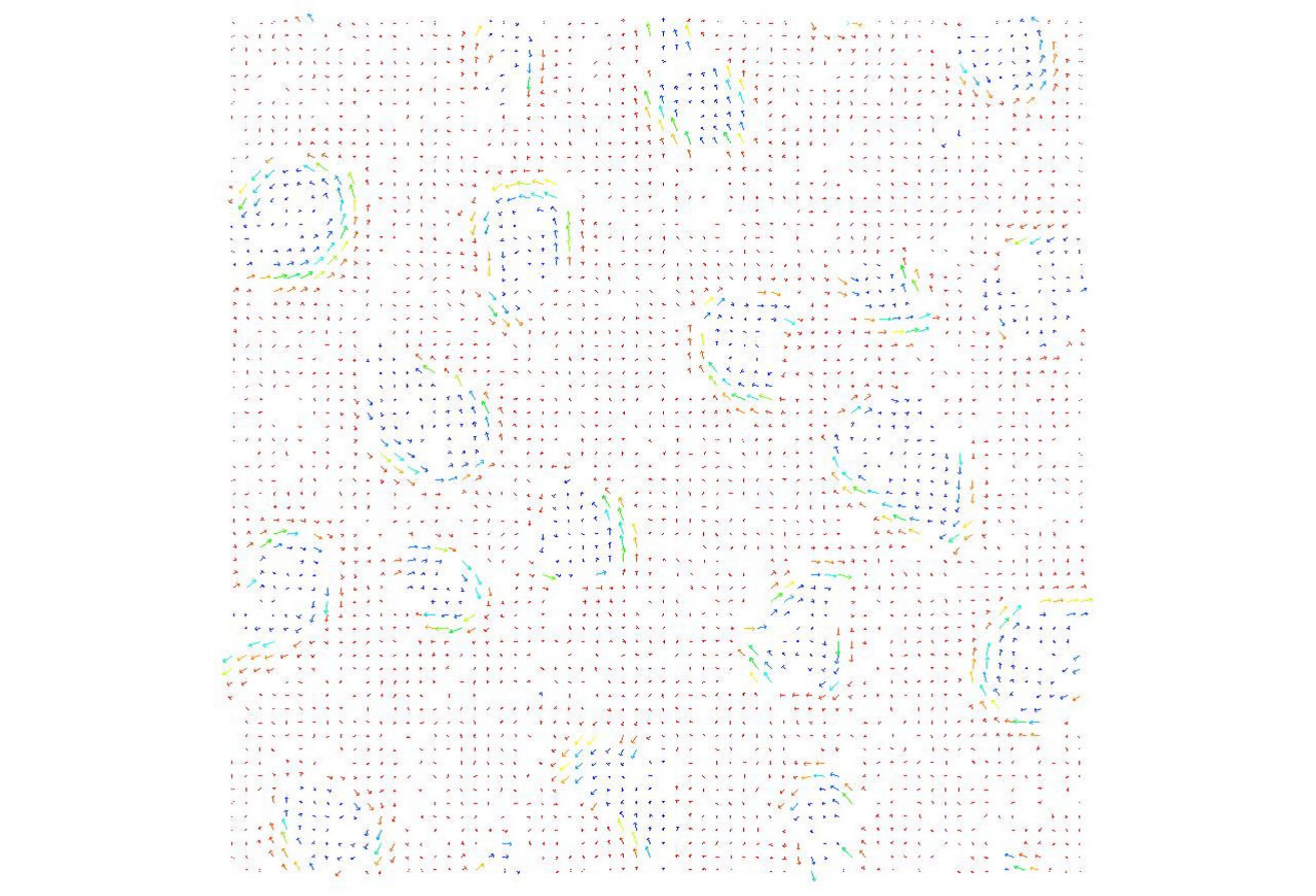}
\caption{Spin texture of the central layer for $\rho = 0.8$. The colors represent the values of $S^z$ in the same way as Fig. 1.} 
\end{figure}
The shapes and the spin orientations of the magnetic bubbles are not regular. They cannot be identified as magnetic skyrmions.

The size of the circular magnetic skyrmion is determined in this paper as follows. The approximate radius is defined as $n \sim n + 1$, where the integers $n$ and $n + 1$ fulfill the condition that the number of lattice sites with $0.9\le S^z \le 1.0$ is smaller for $n$ but larger for $n + 1$ than that with $-1.0 \le S^z \le -0.9$. In this way, the directions of the spins almost fully cover the solid angle of $4\pi$. This condition  should be satisfied by skyrmions. For the nonrandom case ($\rho = 1.0$) and $1\%$ magnetic holes, the radii of the skyrmions are the same. They are $r = 8 \sim 9$, $9 \sim 10$, and $10 \sim 11$ for two skyrmions, one skyrmion, and one skyrmion, respectively. For $\rho = 0.95$, there are two skyrmions with $r = 8 \sim 9$. For $\rho = 0.9$, $r = 6 \sim 7$ for two circular skyrmions.

The number distributions of $S^z$ for each circular skyrmionic bubbles of the central layer are calculated. The values of $S^z$ is divided with the step of $0.1$ and the number of sites that belong to each interval of the $S^z$ is counted. They are shown in Fig.6 for $\rho = 1.0$, $0.95$, and $0.9$ from left to right.
\begin{figure}
 \begin{minipage}{0.32\hsize}
  \begin{center}
   \includegraphics[width=40mm]{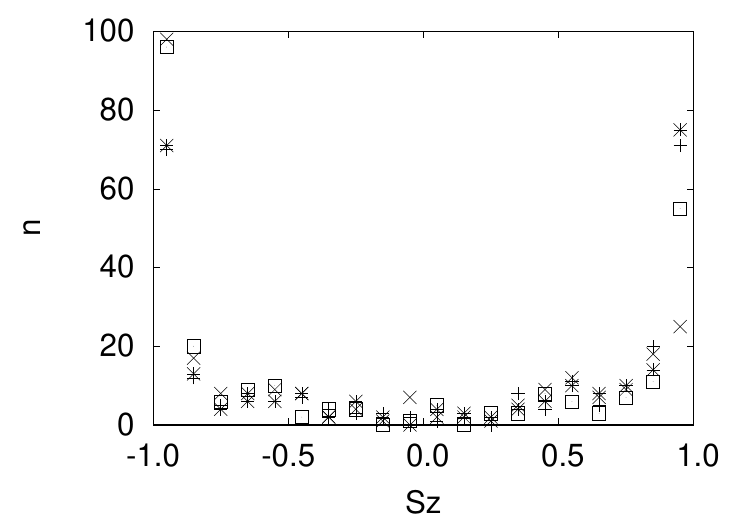}
  \end{center}
 \end{minipage}
 \begin{minipage}{0.32\hsize}
  \begin{center}
   \includegraphics[width=40mm]{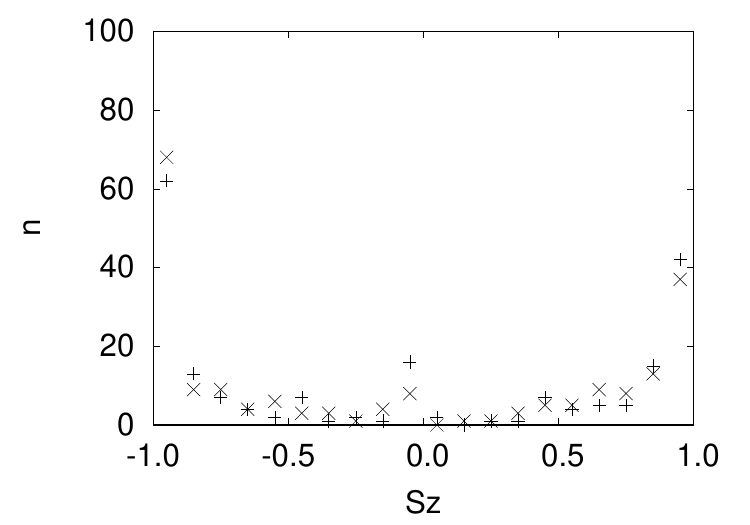}
  \end{center}
 \end{minipage}
 \begin{minipage}{0.32\hsize}
  \begin{center}
   \includegraphics[width=40mm]{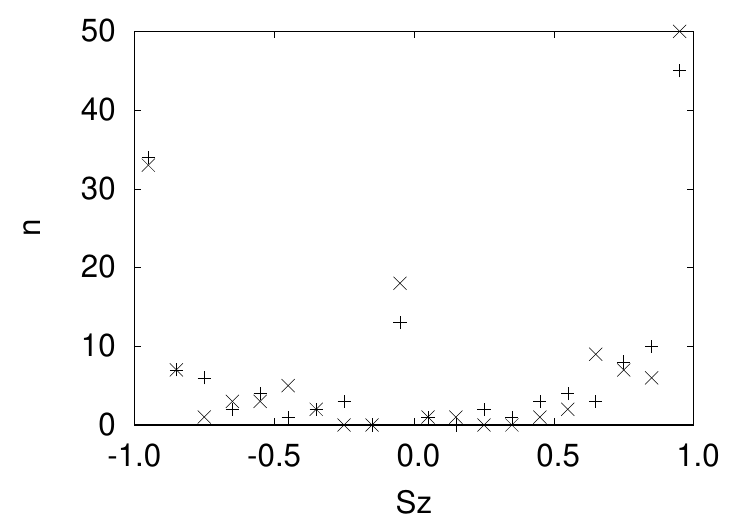}
  \end{center}
 \end{minipage}
\vspace{0.5cm}
\caption{Number distributions for Sz in each circular skyrmion of the central layer for $\rho = 1.0$, $\rho = 0.95$ and $0.9$ from left to right.}
\end{figure}
The peak near $S^z = 0.0$ seems to become larger as the magnetic holes increase although the number of the skyrmions investigated is small. Spin texture of the magnetic skyrmions may change gradually as the randomness increases.

\section{Summary and Discussion}
Effects of nonmagnetic holes on skyrmionic bubbles in a Heisenberg model with dipole-dipole interactions have been investigated by solving the stochastic LLG equation numerically. Both left- and right-handed spin swirling skyrmions appear for not so large proportion of the nonmagnetic holes ($\rho \ge 0.9$). As the nonmagnetic holes increase, some circular skyrmionic bubbles deform ($\rho = 0.99$). For larger nonmagnetic hole ratio ($\rho = 0.95$), some of the magnetic bubbles lose topological character and number of skyrmions seems to decrease. For even larger nonmagnetic hole ratio ($\rho = 0.9$), in addition to smaller circular skyrmions and a little deformed skyrmions, elongated skyrmions (bimerons) appear. Bimerons have been observed also in the system with the DM interaction and nonmagnetic impurities.

Spin textures of the magnetic skyrmions seem to be influenced by the existence of the nonmagnetic holes. As the nonmagnetic holes increase, the proportions of spins with $S^z \simeq 0.0$ seem to increase.

All of the above conclusions should be strengthened by future simulations with various random hole realizations and random initial spin orientations with longer time numerical calculations and larger system sizes. 

Size and domain wall width of the skyrmionic bubbles in the Heisenberg model with dipolar interactions vary with the parameters $\omega$, $\lambda$, and $h$\cite{y, y4}. Also thickness of the system can influence the size and domain wall width\cite{y5}. Effects of the nonmagnetic holes for various parameters and thicknesses of the system should be investigated in the future. 


\end{document}